\documentclass[11pt]{article}
\usepackage{fullpage,xcolor}
\usepackage{enumitem}

\usepackage[colorlinks, citecolor=blue, linkcolor=black]{hyperref}
\usepackage{amssymb,amsmath,amsthm}
\usepackage[linesnumbered,boxed,noend]{algorithm2e}
\usepackage{comment}
\newtheorem{THEOREM}{Theorem}
\newtheorem{PROPOSITION}[THEOREM]{Proposition}
\newcommand{\restatedname}{}
\newtheorem*{restatedthm}{\restatedname}
\newenvironment{restated}[1]{\renewcommand{\restatedname}{#1}\begin{restatedthm}[restated]}{\end{restatedthm}}
\newtheorem{COROLLARY}[THEOREM]{Corollary}
\newtheorem*{nonumtheorem}{Theorem}
\newtheorem{theorem}{Theorem}[section]

\newtheorem{conjecture}[theorem]{Conjecture}
\newtheorem{corollary}[theorem]{Corollary}

\newtheorem{definition}[theorem]{Definition}

\newtheorem{lemma}[theorem]{Lemma}

\newtheorem{remark}[theorem]{Remark}

\newcommand{\set}[2][]{{\left\{#2\right\}}^{#1}}
\newcommand{\bools}[1]{\set[#1]{0,1}}

\newcommand{\abs}[1]{\left|{#1}\right|}
\newcommand{\size}[1]{\abs{#1}}

\newcommand{\restrict}[1]{| _{#1}}

\newcommand{\half}{\frac{1}{2}}

\newcommand{\BigO}{O}

\newcommand{\Image}[1]{\mathrm{Im} \left( #1 \right) }

\newcommand{\poly}{\mathrm{poly}}

\newcommand{\dist}{\Delta}

\newcommand{\ignore}[1]{}

\newcommand{\co}{\mathsf{co}}
\newcommand{\OUP}{\mathsf{OUP}}
\newcommand{\UP}{\mathsf{UP}}

\newcommand{\BPP}{\mathsf{BPP}}
\newcommand{\PTIME}{\mathsf{P}}
\renewcommand{\P}{\mathsf{P}}
\newcommand{\PP}{\mathsf{PP}}
\newcommand{\IP}{\mathsf{IP}}

\newcommand{\ppoly}{\mathsf{P/poly}}
\newcommand{\PSPACE}{\mathsf{PSPACE}}

\newcommand{\AM}{\mathsf{AM}}
\newcommand{\SZK}{\mathsf{SZK}}
\newcommand{\ZPP}{\mathsf{ZPP}}
\newcommand{\FZPP}{\mathsf{FZPP}}
\newcommand{\NP}{\mathsf{NP}}
\newcommand{\coAM}{\mathsf{coAM}}
\newcommand{\pr}{\mathsf{pr}}
\newcommand{\ONP}{\mathsf{ONP}}
\newcommand{\MA}{\mathsf{MA}}
\newcommand{\OMA}{\mathsf{OMA}}
\newcommand{\OtP}{\mathsf{O_2^P}}
\newcommand{\OLtP}{\mathsf{OL_2^P}}
\newcommand{\LtP}{\mathsf{L_2^P}}
\newcommand{\StP}{\mathsf{S_2^P}}
\newcommand{\MCSP}{\mathsf{MCSP}}
\newcommand{\MKTP}{\mathsf{MKTP}}
\newcommand{\Avoid}{\mathsf{Avoid}}
\newcommand{\HSP}{\mathsf{HSP}}
\newcommand{\OGTD}{\mathsf{OGTD}}
\newcommand{\TFNP}{\mathsf{TFNP}}
\renewcommand{\P}{\mathsf{P}}
\newcommand{\CC}{\operatorname{CC}}
\newcommand{\TEST}{\mathsf{TEST}}
\newcommand{\CORRECT}{\mathsf{CORRECT}}
\newcommand{\COMPUTE}{\mathsf{COMPUTE}}

\newcommand{\bsize}{\mathsf{SIZE}}
\newcommand{\YP}{\mathsf{YP}}

\begin{document}

\title{$\MCSP$ as an Oracle: Range Avoidance and Fixed-Polynomial Circuit Lower Bounds\thanks{A preliminary preprint containing part of these results appeared as~\cite{HV25}.}}

\author{Edward A. Hirsch\thanks{Department of Computer Science, Ariel University, Israel. This research was conducted with the support of the State of Israel, the Ministry of Immigrant Absorption, and the Center for the Absorption of Scientists. Email: {\tt edwardh@ariel.ac.il}} \and Ilya Volkovich\thanks{Computer Science Department, Boston College, Chestnut Hill, MA. 
    Email: {\tt ilya.volkovich@bc.edu}}}

\date{December 23, 2026}

\maketitle

\begin{abstract}
A recent result of Ghentiyala, Li, and Stephens-Davidowitz ({\itshape STOC\/}, 2026) shows that any language reducible to the Range Avoidance Problem ($\Avoid$) via deterministic or randomized Turing reductions is contained in $\AM \mathrel{\cap} \coAM$. We present a different potential avenue for obtaining the same result via the Minimum Circuit Size Problem ($\MCSP$).

We also establish fixed-polynomial circuit lower bounds for the class $\ONP^{\MCSP[1]}$. Previously, among classes with access to an $\MCSP$ oracle, such lower bounds were established by Impagliazzo, Kabanets, and Volkovich ({\itshape Computational Complexity\/}, 2023) for $\ZPP^\MCSP/1$ and $\pr\ZPP^\MCSP$. For uniform classes of languages, other smallest known classes
with such lower bounds are $\OLtP$ (Hirsch, Volkovich, and Williams, {\itshape ECCC\/}, 2026) and $\PP$ (Vinodchandran, {\itshape Theoretical Computer Science\/}, 2005).
\end{abstract}

\section{Introduction}

\subsubsection*{Range Avoidance}
The \emph{Range Avoidance} ($\Avoid$) problem is defined as follows: given a Boolean circuit $C: \bools{n} \to \bools{m}$ with $m > n$, output a string $y \in \bools{m}$ such that $y \not \in \Image{C}$, i.e., such that $y$ does not have a pre-image w.r.t. $C$. It has been studied in bounded arithmetic since the 1980s \cite{PWW88,Krajicek01,JerdWPHP} (see also Kraj\'{\i}\v{c}ek's book \cite{KraGen25}), where it is known as the dual weak pigeonhole principle (dWPHP). Its ``new life'' in computational complexity theory began with the work of Kleinberg, Korten, Mitropolsky, and Papadimitriou and quickly attracted significant attention in computational complexity \cite{KKMP21,korten2022hardest,korten25survey}. 

$\Avoid$ is a natural example of a total search problem, that is, a search problem for which a solution always exists. Furthermore, a randomly selected element of $\bools{m}$ is a solution with probability at least $1 - \frac{1}{2^{m-n}}$. Thus, the hardest instances\footnote{In the related problem $\mathsf{Empty}$, the domain has just one \emph{element} fewer than the codomain. It is apparently much harder: every problem in $\mathsf{FNP}$ reduces to it \cite{KKMP21}.} occur at \emph{stretch $n+1$}, that is, when $m = n+1$, in which case the trivial randomized algorithm could succeed with probability close to $\half$. In order to amplify the success probability, one could, naturally, draw several random samples and check them with an $\NP$ oracle. This results in a ``zero-error'' $\FZPP^{\NP}$ algorithm \cite{KKMP21}. The $\NP$ oracle, however, appears to be necessary for this approach, since it is $\co\NP$-hard to verify a correct solution even when one is presented,
and it is also unclear how to efficiently identify a correct solution among several candidate solutions.
In~\cite{CGLOSSD24}, it was asked how high the success probability of an efficient randomized algorithm for $\Avoid$ can be, noting that even success probability $\half+\frac1n$ at stretch $m=n+1$ is still open. Their main result is a conditional answer: if no auxiliary-input one-way functions exist, then, for every constant $c>0$, there is a randomized polynomial-time algorithm that solves $\Avoid$ with probability greater than $1-\frac1{n^c}$ \cite{CGLOSSD24}. We consider the following variant of their question:
\begin{quote}
\emph{``Can we amplify the success probability of solving $\Avoid$ without an $\NP$ oracle, or at least using an oracle for an easier problem?''}
\end{quote}
Ghentiyala, Li, and Stephens-Davidowitz~\cite{GLSD26} gave two answers of this kind: assuming sufficiently strong pseudorandom generators, a randomized one-query reduction from $\Avoid$ to a single problem in $\TFNP$ that succeeds with probability $1-\frac1{n^c}$ for every $c$; and, unconditionally, a $\mathsf{SearchAMA}$ protocol for $\Avoid$.

\subsubsection*{MCSP}
In the \emph{Minimum Circuit Size Problem} ($\MCSP$), we are given the truth table $tt \in \bools{2^n}$ of a Boolean function $f\colon \bools{n} \to \bools{}$ and a parameter $0 \leq s \leq 2^n$, and the goal is to determine whether $f$ can be computed by a Boolean circuit of size at most $s$. The problem shares a similar fate to $\Avoid$: although its origins trace back to the 1950s (see e.g. \cite{Trakhtenbrot84}), the interest in the problem was renewed following its reintroduction by Kabanets and Cai in \cite{KabanetsCai00}.
Obviously, $\MCSP \in \NP$.
However, the true complexity of the problem remains unknown. In particular, it is open whether $\MCSP$ is $\NP$-hard under deterministic polynomial-time many-one reductions; such hardness would imply separations beyond current techniques, such as $\mathsf{EXP}\neq\ZPP$ \cite{MW17} (see also \cite{HP15}).
Nevertheless, several recent results provide evidence of $\NP$-hardness of $\MCSP$ under more general notions of reduction. Variants of $\MCSP$ are $\NP$-hard under randomized reductions: circuit minimization for multi-output functions \cite{ILO20},
for oracle circuits whose oracle's truth table is part of the input \cite{Ilango20b}, 
and for partial truth tables \cite{Hirahara22}. 
For a random oracle $O$, Ilango \cite{Ilango23} reduced $\NP$ to $\MCSP^O$, the version of $\MCSP$ asking about the minimal size of a circuit using $O$-gates, his deterministic polynomial-time reduction also queries $O$. He also showed that $\NP\subseteq\P^{\MCSP^O}/\poly$ 
None of these results places $\NP$ even in $\BPP^{\MCSP}$. 
Finally, for every oracle $B$, the truth tables on which $\MCSP^B$ answers ``no'' at a suitable size threshold form a natural property \cite{RazborovRudich97} (see \cite{KabanetsCai00} and our Section~\ref{sec:prelim}).

\subsubsection*{Reductions to $\MCSP$}
The initial purpose of this paper was to connect $\Avoid$ to $\MCSP$ in a natural setting:
under randomized Turing reductions.
Recently Ghentiyala, Li, and Stephens-Davidowitz \cite{GLSD26}
connected it to Arthur--Merlin protocols and showed that $\BPP^{\Avoid}\subseteq\AM\mathrel{\cap}\coAM$
(a corresponding statement holds for the promise versions of these classes).
As observed in~\cite{ILW23} and~\cite{CGLOSSD26} (cf. \cite{GLSD26}), an $\Avoid$ oracle is useless for queries with large stretch: if a polynomial-time randomized reduction on inputs of length $N$ makes at most $q(N)$ queries, each on a circuit $C\colon\bools{n}\to\bools{m}$ with $m-n\geq s(N)$, then answering every query by a fresh uniformly random string of length $m$ fails with probability at most $q(N)\,2^{-s(N)}$, which is $o(1)$ for $s(N)$ growing strictly faster than $\log N$. What happens for smaller stretch, in particular in the hardest case $m=n+1$?

Li and Yang \cite{LiYang26} 
recently showed that deterministic polynomial-time reductions making $O(\log n)$ adaptive queries to $\Avoid$ can be simulated in randomized polynomial time without any oracle, even at stretch~$1$: $\P^{\Avoid[O(\log n)]}\subseteq\BPP$, and the same holds true for promise problems. Their simulation decides the language without finding solutions to the queries, and for randomized reductions it is known to extend only under a stronger notion of correctness (see Remark~4 in \cite{LiYang26}.
We observe that even in this case, for randomized reductions making polynomially many adaptive queries,
one can replace the $\Avoid$ oracle
with an oracle for $\MCSP$.

At face value, $\BPP^{\MCSP}$ and $\AM \cap \coAM$ appear to be incomparable given our current state of knowledge. However, Hirahara and Watanabe~\cite{HW16} 
have put into $\AM\cap\coAM$ all languages reducible to $\MCSP$ by \emph{oracle-independent} randomized reductions that make one query and have negligible error; here ``independence from the oracle'' means that the reduction also works with $\MCSP^B$ in place of $\MCSP$, for every oracle $B$
(thus questions are asked about circuits with $B$-gates and not just regular Boolean circuits).
We \emph{conjecture} that the same holds true for polynomially many adaptive queries; this would give another proof that $\BPP^{\Avoid}\subseteq\AM\cap\coAM$.
For a further discussion, see Section~\ref{sec:oracle independent}.

\subsubsection*{Fixed-polynomial lower bounds}

The first result of this flavor was established by Kannan \cite{Kannan82} who proved that, for every $k$, there exist languages in the polynomial hierarchy (in fact, in $\Sigma_2^{\P}$) that cannot be computed by Boolean circuits of size $O(n^k)$.
Subsequent improvements \cite{BCGKT96,KW98,Cai2007,Santhanam09,CR11} established fixed-polynomial circuit lower bounds for significantly smaller complexity classes. Vinodchandran~\cite{Vinodchandran05} 
proved such bounds for $\PP$, a class not known to be in the polynomial hierarchy. Aaroson \cite{Aaronson06} extended the proof to quantum circuits.
More recently, Gajulapalli, Li, and Volkovich~\cite{GLV24} 
proved 
fixed-polynomial circuit lower bounds for languages in
$\OtP$~\cite{CR06}, the input-oblivious version of $\StP$ (the symmetric second level of the polynomial hierarchy,
where either the yes-prover has a witness that beats all the witnesses of the no-prover, or vice versa). 
Korten and Pitassi \cite{KP24} introduced $\LtP$,
a subclass of $\StP$ that orders all the witnesses
using a polynomial-time computable linear order, 
the first bit of the minimum is the answer.
Hirsch, Volkovich, and
Williams~\cite{HVW26}
obtained such bounds for
its \emph{input-oblivious} version $\OLtP$
(obliviousness means that the minimum depends on the input length and not on the input\footnote{In fact, \cite{HVW26} uses an equivalent reformulation called $\textsf{OMIN}$ where even the order itself is oblivious of the input.})
and showed that
$\OLtP \subseteq (\OUP\cap\co\OUP)^{\ONP[1]}$, 
where $\OUP$ is the \emph{input-oblivious} version of the class $\UP$ of unambiguous polynomial-time computations and $\ONP$ \cite{FSW09} (cf. \cite{GoldreichMeir2015}) is the \emph{input-oblivious} version of $\NP$
(in both cases obliviousness means that for each input length $n$ there exists a witness $w_n$ that certifies all the ``yes''-instances of length $n$; for $\OUP$ it is the same and the only witness for every positive instance of length $n$). 

Nevertheless, obtaining such lower bounds for $\NP$, or even $\P^\NP$, remains elusive. Fortnow, Santhanam, and Williams~\cite{FSW09} showed that, for each
fixed $k \geq 1$, $\NP \nsubseteq \bsize[n^k]$
if and only if $\ONP/1 \nsubseteq \bsize[n^k]$. 
Santhanam~\cite{Santhanam09} proved
fixed-polynomial circuit lower bounds for $\MA/1$ and $\pr\MA$
(it can be easily observed that his proof yields fixed-polynomial circuit lower bounds for $\OMA/1$ and $\pr\OMA$, the oblivious versions of $\MA/1$ and $\pr\MA$, respectively). 
Vereshchagin \cite{Vereshchagin92} have shown that $\pr\MA \subseteq \PP$. Given that, the above lower bounds cannot be proved by relativizing techniques: Aaronson~\cite{Aaronson06} 
constructed an oracle relative to which $\PP$, and hence  $\pr\MA$ 
has circuits of linear size (cf. \cite{Santhanam09}). 

Volkovich~\cite{Volkovich14c}
used Santhanam's approach to obtain fixed-polynomial circuit lower
bounds for $\BPP/1$ under a learnability assumption; he also proved, unconditionally, such lower bounds for $\NP^O$ for every language $O$ that is ``consistent'' with a  $\pr\BPP$-complete problem
Impagliazzo, Kabanets, and Volkovich~\cite{IKV23b} obtained unconditional
fixed-polynomial circuit lower bounds both for languages in
$\ZPP^{\MCSP}/1$ and for promise problems
 in
$\pr\ZPP^{\MCSP}$. Except for $\NP^O$, these results concern promise problems or languages with one bit of a non-uniform advice, and it is unclear how to convert them into lower bounds for uniform classes of languages.

\subsection{Results}
We first observe that the success probability of solving $\Avoid$ can be amplified with an $\MCSP$ oracle, even at stretch one. It can be inferred from two known results: the algorithm of~\cite{CGLOSSD24} 
and a theorem of~\cite{HiraharaThesis}. 
We give a short direct proof in Section~\ref{sec:avoid}.

\begin{PROPOSITION}
\label{THM:main1} 
There exists a randomized algorithm that given a small $\varepsilon$ in unary (as $1^{\lceil 1/\varepsilon\rceil}$), a Boolean circuit $C\colon \bools{n} \to \bools{m}$ (for $m>n$), and oracle access to $\MCSP$, outputs a string $y \in \bools{m}$ such that $y \not \in \Image{C}$, with probability at least $1 - \varepsilon$, in time polynomial in $1/\varepsilon$ and the size of $C$.
\end{PROPOSITION} 

As an immediate corollary, we obtain an upper bound on the set of all languages (and promise problems) that reduce to $\Avoid$ (with any stretch!) via randomized Turing reductions.

\begin{COROLLARY}\label{cor:cor}
$\BPP^{\Avoid} 
\subseteq \BPP^{\MCSP}$, and similarly for the promise classes. 
\end{COROLLARY}

Then, we continue to fixed-polynomial lower bounds. Finding a truth table of high circuit complexity is an instance of $\Avoid$ \cite{korten2022hardest}. Therefore, a \emph{single-valued} algorithm for $\Avoid$ with an $\MCSP$ oracle, which returns the same non-image in (almost) every run, would immediately give fixed-polynomial circuit lower bounds for $\BPP^{\MCSP}$ (see Remark~\ref{rem:single-valued}). Yet, the algorithm of Proposition~\ref{THM:main1} is not single-valued since different runs may return different non-images and, as a result, no lower bound follows. A nondeterministic verifier, however, can guess a hard truth table and certify its hardness with a single $\MCSP$ query.

We prove fixed-polynomial lower bounds for $\ONP^{\MCSP[1]}$. In this class, the verifier is a deterministic polynomial-time machine that makes at most one query to $\MCSP$ on each pair $(x,w)$; as in $\ONP$, a single witness $w_n$ must be accepted for every positive instance of length $n$, and no witness is accepted together for a negative instance \footnote{In fact, the single query to $\MCSP$ is always of the negative polarity, as we are interested truth tables without small circuits.}.

\begin{THEOREM}
\label{THM:main2} 
For any $k \geq 1$, $\ONP^{\MCSP[1]} \not \subseteq \bsize[n^k]$.
\end{THEOREM} 

The result of \cite{Volkovich14c}, 
gives fixed-polynomial lower bounds for $\NP^O$ for every language $O$ consistent with a $\pr\BPP$-complete problem; the proof there uses an oblivious witness and two queries to $O$. We replace the promise oracle $O$ by a single query to $\MCSP$: the witness also contains a hard truth table, the query certifies that it is hard, and this hard function is use to derandomize the verifier 
following the hardness vs randomness paradigm of Nisan \& Widgerson \cite{NisanWigderson94}, 
as in the proof of $\BPP\subseteq\ZPP^{\MCSP}$ by Kabanets and Cai \cite{KabanetsCai00}. This gives a single class defined by a natural oracle. Compared to the bounds of \cite{IKV23b} for $\ZPP^{\MCSP}/1$, our class needs no non-uniform advice, at the price of a nondeterministic (but \emph{still input-oblivious}) verifier.

We note that the containment $\ZPP^{\MCSP} \subseteq \ONP^{\MCSP}$ transfers the
lower bound for $\ZPP^{\MCSP}/1$ of \cite{IKV23b} to $\ONP^{\MCSP}/1$, \emph{with} the advice bit and \emph{without} a one-query guarantee.

\subsection{Techniques and related work}

\paragraph{Range avoidance.} The procedure behind Proposition~\ref{THM:main1} is similar to the procedure
used by \cite{CGLOSSD24}: pick a uniformly random $y\in\bools{m}$, try to invert $C$ on $y$, and output $y$ if the inversion fails --- the difference is that they use inversion
of a certain type of one-way functions and
we use just $\MCSP$. 
The analysis of this procedure compares two distributions on $\bools{m}$: the uniform distribution and the distribution $C(U_n)$ of $C(x)$ for a uniformly random $x\in\bools{n}$. Every image point has probability at least $2^{-n}$ under $C(U_n)$. Hence, if the inverter errs with probability at most $\eta$ on $C(U_n)$, then a uniformly random $y$ is an image point on which the inversion fails with probability at most $2^{n-m}\eta$ \cite[Lemma~2.20]{CGLOSSD24}. \cite{CGLOSSD24} use this estimate to solve a version of the $\Avoid$ problem 
$\mathsf{CollisionAvoid}$ \footnote{In $\mathsf{CollisionAvoid}$, the input is a length-preserving circuit $C : \bools{n} \to \bools{n}$. The goal is now either to output an element $y \in \bools{n}$ that is not in the image of $C$ or to output $x \in \bools{n}$ such that the image $C(x)$ is unique.}

with any sufficiently good inverter 
\cite{CGLOSSD24},
reduce $\Avoid$ to $\mathsf{CollisionAvoid}$ \cite{CGLOSSD24},  
and obtain the inverter from the assumption that auxiliary-input one-way functions do not exist. 

We obtain it from an $\MCSP$ oracle instead. By Hirahara's result 
\cite{HiraharaThesis}, 
a single randomized machine with access to any sufficiently large and useful natural property inverts every polynomial-time computable function on a $1-1/t$ fraction of its random outputs, for every polynomial $t$; the earlier theorem of Allender et al.~\cite[Theorem~45]{ABKMR06} gives only inverse-polynomial success. Since $\MCSP^B$ provides such a natural property for every oracle $B$, the reduction is oracle-independent and yields
\[
  \BPP^{\Avoid} 
  \subseteq\bigcap_{B}\BPP^{\MCSP^{B}}.
\]
In the same way, Hirahara's inverter and \cite[Lemma~4.1]{CGLOSSD24} solve $\mathsf{CollisionAvoid}$ with an $\MCSP$ oracle.

\cite{CGLOSSD24} also gave zero-error
randomized reductions from $\Avoid$ to two promise problems concerning
Kolmogorov complexity. For a circuit $C$ of size $g$, their reduction to
$\mathsf{GapMKtP}$~\cite[Theorem~A.2]{CGLOSSD24} assumes a stretch of
$\omega(\log g)$ and uses incompressibility to certify that a candidate
lies outside the image of $C$.

Li and Yang~\cite{LiYang26} also compare the two distributions. For a query of stretch one, they estimate the acceptance probabilities $p$ and $q$ of the reduction when the query is answered by a uniformly random string and by $C(u)$ for a uniformly random $u$, respectively; then $2p-q\geq1$ on yes-instances and $2p-q\leq0$ on no-instances. A recursive version of this estimate handles $k$ adaptive queries in time $2^{O(k)}$ times a polynomial. Their simulation decides the language without answering the queries; ours, on the other hand, answers \emph{every} query, which allows polynomially many queries and randomized reductions, however requires the $\MCSP$ oracle.

Ilango, Li, and Williams~\cite{ILW23} 
considered $\Avoid$ algorithms with an oracle that inverts the input circuit in the worst case. They showed that assuming the existance of indistinguishability obfuscation  and that $\co\NP$ is not infinitely often in $\AM$, no deterministic polynomial-time algorithm solves $\Avoid$ with $O(1)$ such queries, whereas polynomially many queries suffice under standard derandomization assumptions. Our inverter only needs to succeed on average, and our algorithm is randomized.

\paragraph{Lower bounds and a related collapse.} The idea of taking a hard language
and padding it to the point where it is just as hard (or easy) as we need,
is due to Santhanam~\cite{Santhanam09}.
However, we replace the non-uniform advice in this construction
by the use of the $\MCSP$ oracle.
The witness for an input of length $n$ consists of circuits computing
the slices of a ``conveniently hard'' 
(that is, downward self-reducible and self-correctable)
$\PSPACE$-complete language up to the length of the padded input, 
and a hard truth table. 
One negative answer of $\MCSP$ certifies that the truth table is indeed hard.
One can checks the circuits level by level, using downward self-reducibility and self-correctability,
but these procedures are randomized.
We use the hard function that we have in order to derandomize them.  
The padded language is defined by the existence of a witness passing these checks
(the $\MCSP$ check and the derandomized procedure for checking the correctness of circuits).
If (at least) one such witness exists, then every passing witness decodes the whole slice correctly
(if none exists, the slice is just empty --- this removes the non-uniform advice bit used in Santhanam's proof).

As in \cite{Santhanam09} and many other papers, our lower bound follows by a ``win-win argument'':
if $\PSPACE\not\subseteq\ppoly$, the above construction produces a
hard language in $\ONP^{\MCSP[1]}$; otherwise a collapse occurs and 
then the lower bound follows from Kannan's lower bounds for $\mathsf{PH}$.
We observe that this collapse to $\ONP^{\MCSP[1]}$
in fact gives more: the class to which $\PSPACE$ collapses
is (of course) symmetric and it can be characterized
using ``two-stage'' computations
(either by partial relativization of Aaronson and Drucker's ``untrusted advice'' class $\YP^*$ \cite{AD14}
or by considering the $\mathsf{OGTD}$ model of \cite{HV26a} with
a $\P^{\MCSP[1]}$ tester for untrusted advice and a polynomial-time deterministic (oracle-free) decoder).

Eventually, we observe that nonempty slices of our hard language conform to
the definition of $\OLtP$ (it does not give another new lower bound,
because fixed-polynomial lower bounds for $\OLtP$ are already known \cite{HVW26};
however, it helps locate this language on the map).

\subsection{Organization of the paper}

Section~\ref{sec:prelim} contains definitions. Section~\ref{sec:avoid} recalls the inversion theorems, proves Proposition~\ref{THM:main1} and Corollary~\ref{cor:cor}, discusses oracle-independent reductions and our conjecture, and explains why a single-valued algorithm for $\Avoid$ would give fixed-polynomial lower bounds. Section~\ref{sec:lower} proves Theorem~\ref{THM:main2}. Section~\ref{sec:questions} lists open questions.

\section{Preliminaries}\label{sec:prelim}
We begin by formally defining and recalling the relevant problems.

\begin{definition}[{$\protect\Avoid$}]
Given a Boolean circuit $C: \bools{n} \to \bools{m}$ with $m>n$, find a string $y \in \bools{m}$ such that $y \not \in \Image{C}$.
\end{definition}
{An \emph{$\Avoid$ oracle} is a function $O$ that maps every circuit $C\colon\bools{n}\to\bools{m}$ with $m>n$ to a string $O(C)\notin\Image{C}$.} 
A language $L$ is in $\BPP^{\Avoid}$ if there exists probabilistic a \textbf{fixed} polynomial-time oracle machine $M$ satisfies $$\Pr[M^O(x)=L(x)]\geq 2/3$$ \textbf{for every} $\Avoid$ oracle $O$ and every input $x$. We stress that the machine $M$ must decide the exact same language $L$, relying solely on the guarantee that $O$ returns a string outside the image of the corresponding circuit.
Promise classes are defined similarly.

\begin{definition}[{$\protect\MCSP$, $\protect\MCSP^B$}]
Given the truth table $tt \in \bools{2^n}$ of an $n$-variate Boolean function $f : \bools{n} \to \bools{}$ and a parameter $0 \leq s \leq 2^n$, decide whether $f$ can be computed by a Boolean circuit of size at most $s$. In the ``relativized'' version of the problem, $\MCSP^B$, the Boolean circuit is also allowed to use $B$-oracle gates (of any arity), where a $B$-oracle gate with $k$ inputs contributes $k+1$ to the size of the circuit
\end{definition}

\begin{definition}[functions, circuits, languages]
In this paper we deal with Boolean functions, i.e., $f\colon\bools{n} \to \bools{}$.
We define the \emph{relative distance} between $f,g\colon\bools{n} \to \bools{}$ as
$\Delta(f,g) = \Pr_{a \in \bools{n}}[ f(a) \neq  g(a)]$.
For $\varepsilon \geq 0$, we say that $f$ is \emph{$\varepsilon$-close} to $g$ if $\Delta(f,g) \leq \varepsilon$,
otherwise we say that $f$ is \emph{$\varepsilon$-far} from $g$.
Let $L \subseteq \bools{*}$ be a language.
We denote by $L \restrict{n}$ the set of the strings of length $n$ in $L$. 
We identify $L\restrict{n}$ with its characteristic function $\bools{n}\to\bools{}$.
We say that $L$  has circuits of size $a(n)$ and denote it by
$L \in \bsize[a(n)]$ if, for every $n \geq 1$, $L \restrict{n}$ can be computed by a Boolean circuit
of size $\BigO(a(n))$. 
\end{definition}

\section[Range Avoidance and Oracle-Independent Reductions]
{Range Avoidance and Oracle-Independent Reductions}\label{sec:avoid}

\subsection{Inversion of polynomial-time computable functions}

Allender et al.~\cite{ABKMR06} showed that sufficiently dense sets of strings with sufficiently high time-bounded Kolmogorov complexity (in an appropriate sense)\footnote{Namely, one needs a language $L$ containing at least $2^{n}/n^k$ bit strings of each length $n$
such that for every $x \in L, \mathsf{KT}(x) \geq |x|^{1/k}$, where $\mathsf{KT}$ denotes their version of
time-bounded Kolmogorov complexity.}
can be used to break (i.e., invert) any polynomial-time computable function. They further observed that such sets can be constructed in
$\PTIME^{\MCSP}$, and hence an $\MCSP$ oracle will suffice for this purpose:

\begin{lemma}[{\protect\cite[Theorem 45 and discussion after that]{ABKMR06}}]\label{lem:Th45}
Let $f_z(x) = f(z, x)$ be {length-preserving, i.e., $f_z\colon\bools{n}\to\bools{n}$ for every $z$, and} computable uniformly
in time polynomial in $\size{x}$ {(so we may assume that $\size{z}$ is bounded by a polynomial in $\size{x}$)}. There exist a probabilistic {polynomial-time} oracle Turing machine $A^\bullet$ and {a polynomial $q$} such that for any $n$ and $z$:
$$\Pr_{\size{x} = n,\;\tau} \left[ f_z \left( A^{\MCSP}(z, f_z(x), \tau) \right) = f_z(x) \right] \geq {1/q(n)},$$
where $x$ is chosen uniformly at random and $\tau$ denotes the randomness of $A$.
\end{lemma}

{The following strong form of inversion is a special case of a theorem of Hirahara \cite[Theorem~3.7 and Corollary~3.8]{HiraharaThesis}; see Remark~\ref{rem:oracle independent} for its general form.}

\begin{lemma}[{\cite[Theorem~3.7]{HiraharaThesis}}]
\label{lem:inv}
There exists a probabilistic oracle Turing machine $M^\bullet$ that given {$0<\varepsilon<1$ in unary} and a Boolean circuit $C$ on $n$ inputs and {$m\geq n$} outputs, runs in time $\poly(\size{C}, 1/\varepsilon)$ 
and satisfies:
$$\Pr_{\size{x} = n,\; \tau} \left[ C \left( M^{\MCSP}({1^{\lceil 1/\varepsilon\rceil}}, C, C(x), \tau) \right) = C(x) \right] \geq 1 - \varepsilon,$$
where $x$ is chosen uniformly at random and $\tau$ denotes the randomness of $M$.
\end{lemma}

\begin{remark}
\label{rem:oracle independent}
One can further observe that the $\MCSP$ oracle in Lemmas~\ref{lem:Th45} and~\ref{lem:inv} can be replaced with $\MCSP^B$ for any language $B$ and, in fact, with any exponentially-useful ``natural property'' in the sense of \cite{RazborovRudich97}.
\end{remark}

\subsection{\texorpdfstring{{Proofs of Proposition~\ref{THM:main1} and Corollary~\ref{cor:cor}}}{Proofs of Proposition 1 and Corollary 2}}

\begin{restated}{Proposition~\ref{THM:main1}}
There exists a randomized algorithm that given $0<\varepsilon<1$ in unary (as $1^{\lceil 1/\varepsilon\rceil}$), a Boolean circuit $C: \bools{n} \to \bools{m}$ (for $m>n$), and oracle access to $\MCSP$, outputs a string $y \in \bools{m}$ such that $y \not \in \Image{C}$, with probability at least $1 - \varepsilon$, in time polynomial in $1/\varepsilon$ and the size\footnote{The size of $C$ formally counts also its $n$ inputs and $m$ outputs.} of $C$.
\end{restated}

\begin{proof}[{Proof of Proposition~\protect\ref{THM:main1}.}]
{Let $M^\bullet$ be the machine from Lemma~\ref{lem:inv}, let $d=\lceil 1/\varepsilon\rceil$, $t=\lceil\log_2(2d)\rceil$, and $\eta=1/(2td)$.}
The following procedure solves $\Avoid$ on input $C:\bools{n} \to \bools{m}$ with high probability:
\begin{enumerate}
    \item Repeat the following $t$ times{, with fresh random choices each time}:
   \begin{enumerate}[label=\roman*)]
    \item Pick $y \in \bools{m}$ uniformly at random.
    \item If  $C \left( M^{\MCSP}({1^{\lceil 1/\eta\rceil}},C, y, \tau) \right) \neq y$ then output $y$ {and halt}; otherwise continue.
    \end{enumerate}
    \item Output {$0^m$}.
\end{enumerate}
{This procedure errs only if (a) in some iteration, $y\in\Image{C}$ and $M$ fails to invert $C$ on $y$, or (b) all $t$ iterations pick $y\in\Image{C}$. Every $y'\in\Image{C}$ satisfies $\Pr_x[C(x)=y']\geq 2^{-n}$; therefore, in one iteration,
\[
\Pr_{y,\tau}[y\in\Image{C}\text{ and the inversion fails}]\leq 2^{n-m}\Pr_{x,\tau}[\text{the inversion of }C(x)\text{ fails}]\leq 2^{n-m}\eta\leq\eta
\]
by Lemma~\ref{lem:inv}; this is the estimate of \cite[Lemma~2.20]{CGLOSSD24}. Hence (a) has probability at most $t\eta=1/(2d)$. Event (b) has probability at most $(2^{n-m})^t\leq 2^{-t}\leq 1/(2d)$, even when $m=n+1$. The total error is at most $1/d\leq\varepsilon$, and the running time is polynomial in $1/\varepsilon$ and $\size{C}$.}
\end{proof}

\begin{restated}{Corollary~\ref{cor:cor}}
$\BPP^{\Avoid} \subseteq \BPP^{\MCSP}$ {, and similarly for the promise classes}.
\end{restated}

\begin{remark}\label{rem:single-valued}
{The algorithm of Proposition~\ref{THM:main1} is \emph{multi-valued}: on the same input, different runs may output different non-images. A \emph{single-valued} algorithm outputs, on every input $C$, one fixed non-image $y_C$ with probability at least $2/3$. A single-valued algorithm for $\Avoid$ with an $\MCSP$ oracle would immediately give fixed-polynomial lower bounds. Indeed, fix $k$, and for each $n$ let $\ell=\lceil (k+2)\log_2 n\rceil$ and let $D_n$ be the circuit that maps the description of a circuit with at most $n^{k+1}$ gates on $\ell$ inputs to its truth table, padding descriptions to a fixed length shorter than $2^\ell$ (for large $n$) and mapping invalid descriptions to $0^{2^\ell}$. Every non-image of $D_n$ is the truth table of a function of circuit complexity greater than $n^{k+1}$ (finding such a table is the canonical instance of $\Avoid$ \cite{korten2022hardest}). Let $L$ be the set of strings $x$ for which the bit of $y_{D_{\size{x}}}$ indexed by the first $\ell$ bits of $x$ equals $1$. A single-valued randomized polynomial-time algorithm for $\Avoid$ with an $\MCSP$ oracle puts $L$ in $\BPP^{\MCSP}$ (and in $\ZPP^{\MCSP}$ if it has zero error). On the other hand, a circuit with $O(n^k)$ gates for $L\restrict{n}$, with all but the first $\ell$ inputs fixed to $0$, would compute $y_{D_n}$ with fewer than $n^{k+1}$ gates for large $n$. Hence $L\notin\bsize[n^k]$, which would give fixed-polynomial lower bounds for $\BPP^{\MCSP}$ (or $\ZPP^{\MCSP}$) without advice; compare \cite{IKV23b}. For multi-valued algorithms this argument fails, because $L$ depends on which non-image is returned. The proof of Theorem~\ref{THM:main2} uses nondeterminism instead: the witness contains a hard truth table (a solution of $\Avoid$ on a circuit like $D_n$), which is certified by a single $\MCSP$ query, and the padded language is defined so that it does not depend on which certified table is used.}
\end{remark}

\subsection{Oracle-independent reductions and comparison to previous results}
\label{sec:oracle independent}
We remark that in the procedure solving $\Avoid$ described above, the machine $M$ operates correctly not only when given oracle access to $\MCSP$ itself, but also when $\MCSP$ is replaced by $\MCSP^B$ for any \emph{arbitrary} oracle $B$.
This notion of \emph{oracle-independent} reductions to $\MCSP$ was introduced by Hirahara and Watanabe \cite{HW16},
who observed that most known reductions to $\MCSP$ (including those of \cite{ABKMR06}) operate in this manner (see \cite[Section~3]{HW16}). In that work, they also studied the power of such reductions.
In particular, they proved the following, where {$\BPP^{A[1]}_{\mathrm{negl}}$ denotes the class of languages reducible to $A$ by a randomized polynomial-time reduction that makes at most one query and has negligible error \cite[Definition~5.1]{HW16}}\footnote{{Hirahara and Watanabe write $\BPP^{A[1]}$ for this class. They also measure the size of an oracle circuit by the length of its description for a particular interpreter \cite[Definitions~2.5 and~2.6]{HW16}. Our reduction is oracle-independent with respect to this measure as well, by the argument of Remark~\ref{rem:oracle independent}: fewer than $2^{h+1}$ truth tables have descriptions of length at most $h$, and an ordinary circuit of size $s$ on $\ell$ inputs has a description of length polynomial in $s+\ell$.}}:

\begin{nonumtheorem}[{\protect\cite[Theorem 1.2]{HW16}}]
If a language $L$ is reducible to $\MCSP$ via an oracle-independent randomized reduction
with negligible error that makes at most one query, then $L \in \AM \mathrel{\cap} \coAM$. 
In other words, \[\bigcap_B \BPP^{\MCSP^B[1]}_{{\mathrm{negl}}} \subseteq \AM \mathrel{\cap} \coAM.\]
\end{nonumtheorem}

{The requirement of negligible error matters because a single query leaves no room for amplification: repeating the reduction $k$ times makes $k$ queries. Thus the theorem does not apply to one-query reductions with constant error, such as error $1/3$; such a reduction can be converted into one with negligible error only by making more queries, and then the theorem no longer applies.}

They also showed that deterministic, oracle-independent, polynomial-time Turing reductions do not provide additional power, \emph{regardless} of the number of queries:

\begin{nonumtheorem}[{\protect\cite[Theorem 1.1]{HW16}}]
$\bigcap \limits _B \PTIME^{\MCSP^B} = \PTIME.$
\end{nonumtheorem}

As our procedure for solving $\Avoid$ is oracle-independent 
(see also Remark \ref{rem:oracle independent}) we obtain the following ``oracle-independent'' extension to Corollary \ref{cor:cor}: 

\begin{corollary}\label{cor:oracle independent}
$\displaystyle \BPP^{\Avoid} \subseteq \bigcap\limits_B \BPP^{\MCSP^B}$.
\end{corollary}

{An intersection over $B$ allows a different reduction for each $B$, whereas our reduction uses the same machine and the same polynomial time bound for all $B$.}

Unfortunately, the above results/characterizations by \cite{HW16} do not apply to our procedure since our reduction is randomized and makes multiple queries. 
Meanwhile, a recent result of Ghentiyala, Li, and Stephens-Davidowitz \cite{GLSD26} shows that $\BPP^{\Avoid} \subseteq\AM\mathrel{\cap}\coAM$. 
{These results are consistent with} the following conjecture, which we put forward:

\begin{conjecture}\label{conj:many}
$\displaystyle\bigcap\limits_B \BPP^{\MCSP^B} \subseteq \AM \mathrel{\cap} \coAM$.
\end{conjecture}
That is, if a language $L$ is reducible to $\MCSP$ via an oracle-independent randomized reduction {with bounded error} then $L \in \AM \mathrel{\cap} \coAM$, regardless of the number of queries. {Even the special case of reductions that use the same machine for all oracles $B$, as ours does, is open.}

{The conjecture is strong. Suppose that a language $L$ reduces, by an adaptive randomized black-box reduction, to inverting some fixed polynomial-time computable (auxiliary-input) function on average, that is, the reduction decides $L$ with every (possibly randomized) inverter that succeeds with probability at least $1-1/t$ on a random output, for a suitable polynomial $t$. By Remark~\ref{rem:oracle independent}, such an inverter can be implemented with an $\MCSP^B$ oracle, for every oracle $B$; hence $L\in\bigcap_B\BPP^{\MCSP^B}$. Thus the conjecture implies that if $\NP$ reduces in this way to inverting a polynomial-time computable function, then $\NP\subseteq\coAM$. Akavia, Goldreich, Goldwasser, and Moshkovitz~\cite{AGGM06} proved this conclusion for non-adaptive reductions; for adaptive reductions, it is known only for special classes of functions (see \cite{AGGM06,BogdanovBrzuska15}).}

Hirahara and Ilango \cite[Theorem V.7]{HiraharaIlango25} prove under a conjunction of three strong complexity and cryptography assumptions that $\MCSP$
is $\NP$-hard to approximate within any constant factor under deterministic
quasipolynomial-time nonadaptive reductions{. Under these assumptions, $\Avoid$ can thus be solved in randomized quasipolynomial time with an $\MCSP$ oracle, by simulating the $\FZPP^{\NP}$ algorithm; Proposition~\ref{THM:main1} needs only polynomial time and no assumptions. Their second assumption, $\co\NP\not\subseteq\mathrm{i.o.}\mathsf{NSIZE}(2^{n^\epsilon})$ for some $\epsilon>0$, also gives $\BPP^{\MCSP[1]}\not\subseteq\AM$: the complement of $\MCSP$ is decidable with one query, and if it were in $\AM\subseteq\NP/\poly$, then the reduction, with the answers to its queries certified nondeterministically, would give quasipolynomial-size nondeterministic circuits for the complement of $\mathsf{SAT}$. However, their result} does not apply to the oracle-independent setting{: by the proof of \cite[Theorem~1.1]{HW16}, an oracle-independent deterministic reduction running in quasipolynomial time would place $\NP$ in deterministic quasipolynomial time, contradicting their second assumption}.

At the same time, Sdroievski, da Silva, and Vignatti \cite{SSV19} devised a randomized algorithm that, given oracle access to {$\MKTP$}, solves the Hidden Subgroup Problem ($\HSP$) 
We note that $\HSP$ is a central problem in the theory of quantum computing. Incidentally, their reduction is also oracle-independent\footnote{Although the formal statement is that $\HSP$ can be solved in $\BPP^\MKTP$, their reduction is actually based on Theorem 45 of \cite{ABKMR06} (Lemma~\ref{lem:Th45}). As in our case, this results in an oracle-independent containment in $\BPP^{\MCSP}$.}. Thus, if true, the conjecture would not only {give another proof that $\BPP^{\Avoid}\subseteq\AM\cap\coAM$}, but would also place $\BPP^{\HSP}$ in $\AM \cap \coAM$.

{Another result consistent with the conjecture} (as observed
 in \cite{HW16}) {is} the result of Allender and Das \cite{AllenderDas14}, which shows that $\SZK \subseteq \BPP^\MCSP$ via an oracle-independent reduction {\cite[Theorem~3.1]{HW16}}. This complements the previously known containment $\SZK \subseteq \AM \cap \coAM$ \cite{Fortnow89,AielloHastad91,Okamoto00} see also \cite{SV03}.

\section[Fixed-Polynomial Lower Bounds]{Fixed-Polynomial Lower Bounds}\label{sec:lower}

\subsection{A ``nice'' $\PSPACE$-complete language and derandomization}\label{sec:convhard}

We use a $\PSPACE$-complete language with two structural properties;

\begin{definition}
\label{def:Conv Hard}
A language $L$ is \emph{conveniently hard} if it is $\PSPACE$-complete and satisfies:
\begin{enumerate}
\item\label{L1} \textbf{Downward self-reducibility:} there is a deterministic polynomial-time oracle machine\linebreak$\COMPUTE^\bullet$ such that $\COMPUTE^{L\restrict{n-1}}(x)=L(x)$ for all $n\geq1$ and $x\in\bools{n}$.
\item\label{L3} \textbf{Self-correctability:} there are a constant $c\geq1$ and a probabilistic oracle machine $\CORRECT^\bullet$, running in time polynomial in $n$ and $t$, such that for all $n,t\geq1$, every $f\colon\bools{n}\to\bools{}$ with $\dist(f,L\restrict{n})\leq n^{-c}$, and every $x\in\bools{n}$, $\Pr[\CORRECT^f(x,1^t)\neq L(x)]\leq 2^{-t}$.
\end{enumerate}
\end{definition}

Trevisan and Vadhan \cite[Theorem~4.3]{TV07} constructed such a language using the arithmetization of quantified Boolean formulas in the proof of $\IP=\PSPACE$ \cite{Shamir92,Shen92}; their self-corrector errs with probability at most $1/3$, which independent repetitions and a majority vote reduce to $2^{-t}$. (Evaluating the oracle calls of $\COMPUTE$ recursively shows that every downward self-reducible language is in $\PSPACE$.) We fix such a language $L$ for the rest of this section. Since $\P^L=\PSPACE$, Kannan's theorem~\cite{Kannan82} gives $\P^L\not\subseteq\bsize[n^k]$ for every $k$.

Santhanam~\cite[Lemma~3.1]{Santhanam09} used a $\PSPACE$-complete language with a same-length instance checker, built from a downward self-reducible and random self-reducible language, to prove fixed-polynomial lower bounds for $\MA/1$. Our verifier instead receives circuits for all slices of $L$ up to the input length and tests them level by level (whether they indeed compute $L|_i$ up to that length). For circuits $C_1,\ldots,C_r$, where $C_i$ has $i$ inputs, let $\TEST(C_1,\ldots,C_r)$ be the following randomized procedure: 

\medskip
\noindent{\emph{Procedure $\TEST(C_1,\ldots,C_r)$}}.\\
For each $i=1,\ldots,r$,\\
--- If $i$ is small enough (less than the constant $r_0$ chosen below in the proof of Lemma~\ref{lem:test}), then compare $C_i$ with the hardwired slice $L\restrict{i}$ on all inputs, and if any comparison fails, reject.\\
--- If $i$ is larger, then\\
--- --- Pick $K=\lceil 20r^{c+1}\rceil$ independent uniformly random $z_1,\ldots,z_K\in\bools{i}$.\\
--- --- If for some $j$, {$C_i(z_j)\neq\COMPUTE^{\CORRECT^{C_{i-1}}(\cdot,1^{20r})}(z_j)$,} here $L \restrict{i-1} =\CORRECT^{C_{i-1}}(\cdot,1^{20r})$

then reject.\\
--- Accept (if no tests fail).
\medskip

Here $C_0$ is the hardwired function $L\restrict{0}$, and all calls of $\CORRECT$ use independent coins. 

\begin{lemma}\label{lem:test}
Let $r\geq1$ and let $C_1,\ldots,C_r$ be circuits, where $C_i$ has $i$ inputs.
\begin{itemize}
\item If $C_i=L\restrict{i}$ for every $i\leq r$, then $\TEST(C_1,\ldots,C_r)$ accepts with probability at least $1-2^{-10r}$.
\item If $\dist(C_i,L\restrict{i})>i^{-c}$ for some $i\leq r$, then $\TEST(C_1,\ldots,C_r)$ accepts with probability at most $2^{-10r}$.
\end{itemize}
\end{lemma}

We derandomize these procedures in the hardness-versus-randomness paradigm of Nisan and Wigderson~\cite{NisanWigderson94}. Certifying the hardness of a guessed truth table by a single negative answer of $\MCSP$ and using the table to derandomize a probabilistic computation is the method of Kabanets and Cai~\cite{KabanetsCai00} (cf. \cite{HW16,IKV18}).
We use the following NW-generator:

\begin{lemma}[Pseudorandom generator from a hard truth table~{\cite[Theorem 6]{Umans03}}]
\label{lem:hard-truth-table-prg}
There exist an integer constant $a \geq 1$ and a deterministic algorithm
$G$ with the following property. Let $s \geq 2$ be an integer, and let
$\mathit{tt} \in \{0,1\}^{2^\ell}$ be the (complete) truth table of a Boolean function
on $\ell$ variables. Suppose that $\CC(\mathit{tt}) > s^a$, where
$\CC(\mathit{tt})$ denotes the minimum size of a Boolean circuit computing
that function. Then, for some seed length $d = O(\ell)$, 
the generator
\[
  G_{s,\mathit{tt}} \colon \{0,1\}^d \longrightarrow \{0,1\}^s,
  \qquad G_{s,\mathit{tt}}(z) := G(s,\mathit{tt},z),
\]
is computable in time polynomial in $2^\ell$ and fools every
$s$-input Boolean circuit of size at most $s$ with error at most $1/s$.
Specifically, for every such circuit $Q$,
\[
  \left|
    \Pr_{z \sim U_d}\!\left[Q(G_{s,\mathit{tt}}(z)) = 1\right]
    -
    \Pr_{r \sim U_s}\!\left[Q(r) = 1\right]
  \right|
  \leq \frac{1}{s},
\]
where $U_j$ denotes the uniform distribution on $\{0,1\}^j$.
\end{lemma}

\noindent Indeed, apply Lemma \ref{lem:hard-truth-table-prg}
with hardness $s^a$ for a sufficiently large constant $a$, so that the output length is at least $s$, and keep the first $s$ output bits; the error $1/m$ for output length $m\geq s$ is at most $1/s$.

\begin{definition}[Derandomized testing and correcting procedures]
Let $S\geq r$ be a size bound,
and let $p(S)>4$ be a big enough (non-decreasing) polynomial that upper bounds the number of random bits used by $\TEST(C_1,\ldots,C_r)$ and by $\CORRECT^{C}(x,1^{20S})$
for circuits with at most $S$ inputs and of size at most $S$, as well as the sizes of the circuits that compute the outcomes of these procedures from their random bits (with the circuits and $x$ fixed). Let $\mathit{tt}$ be a truth table.
\begin{itemize}
\item $Q_S(C_1,\ldots,C_r,\mathit{tt})$ runs $\TEST(C_1,\ldots,C_r)$ with the random bits $G_{p(S),\mathit{tt}}(z)$ for every seed $z$ and returns the majority answer.
\item $R_S(C,x,\mathit{tt})$, for a circuit $C$ with $i\leq S$ inputs, runs $\CORRECT^{C}(x,1^{20S})$ with the random bits $G_{p(S),\mathit{tt}}(z)$ for every seed $z$ and returns the majority answer.
\end{itemize}
\end{definition}

\begin{lemma}
\label{lem:properties of Q,R}
Let $C_1,\ldots,C_r$ be circuits of size at most $S$, where $C_i$ has $i$ inputs, and suppose that $\CC(\mathit{tt})\geq p(S)^{2a}$. Then:
\begin{itemize}
\item If $C_i=L\restrict{i}$ for every $i\leq r$, then $Q_S(C_1,\ldots,C_r,\mathit{tt})=1$.
\item If $Q_S(C_1,\ldots,C_r,\mathit{tt})=1$, then $\dist(C_i,L\restrict{i})\leq i^{-c}$ for every $i\leq r$.
\item If a circuit $C$ with $i\leq S$ inputs and size at most $S$ satisfies $\dist(C,L\restrict{i})\leq i^{-c}$, then $R_S(C,x,\mathit{tt})=L(x)$ for every $x\in\bools{i}$.
\end{itemize}
\end{lemma}

\subsection{Lower bounds}
\label{sec:main}

Let $L$ be the conveniently hard language from Section~\ref{sec:convhard}.
Following (and extending) 
\cite{Santhanam09,Volkovich14c}, we define padded versions of $L$.

\begin{definition}\label{def:padded}
Let $k\geq1$. For $d\ge1$, define $m=2^d$, $S=m^{2k}$, $H=p(S)^{2a}$ and $\ell=\lceil 4a\log_2 p(S)\rceil$, where $a$ and $p$ are as in Lemma~\ref{lem:properties of Q,R}. The language $L^{(k)}$ consists of the strings $1^mx$ (where $m=2^d$ for some $d$) such that
\begin{enumerate}
\item $1\leq r=\size{x}\leq m$.
\item $x\in L$.
\item\label{cond:last} There are circuits $C_1,\ldots,C_r$, where $C_i$ has $i$ inputs and size at most $S$, and there is a truth table $\mathit{tt}\in\bools{2^\ell}$ with $\CC(\mathit{tt})\geq H$, such that $Q_S(C_1,\ldots,C_r,\mathit{tt})=1$.
\end{enumerate}
\end{definition}

Since $H^2\leq 2^\ell<2H^2$ and at most $2^{O(H\log H)}$ truth tables have circuit complexity smaller than $H$, 
choosing $p$ big enough
guarantees that tables $\mathit{tt}\in\bools{2^\ell}$ with $\CC(\mathit{tt})\geq H$ exist for every $m$. Every input of length $n\geq2$ decomposes unambigiously as $1^m\circ x$ with $m$ a power of two and $1\leq\size{x}\leq m$, namely $m=2^{\lfloor\log_2(n-1)\rfloor}$; condition~\ref{cond:last} depends only on $n$.
The main property of the padded languages is that sufficiently
small circuits for $L^{(k)}$ can be used to construct small circuits for $L$. For $r\geq1$, let $s(r)$ be the size of the smallest circuit computing $L\restrict{r}$, and let $\tilde s(r)=\max_{i\leq r}s(i)$.

We proceed similarly to the padding arguments of \cite{Santhanam09} 
adapting them to our condition~\ref{cond:last}:
\begin{lemma}
\label{lem:size}
Let $k \geq 1$. 
Suppose $L^{(k)} \in \bsize[n^k]$. Then $\tilde s(r) = \BigO(r^{k})$ and
in particular, $L \in \bsize[n^k]$. 
\end{lemma}

\begin{proof}
 Let $C'_n$ be circuits for $L^{(k)}\restrict{n}$ of size at most $\beta n^k$. Fix $r\geq1$, let $m$ be the least power of $2$ such that $r\leq m$ and $\tilde s(r)\leq m^{2k}$, and let $n=m+r$. By minimality, $A\leq m<2A$ for $A=\max\{r,\tilde s(r)^{1/(2k)}\}$, hence $n\leq 3A$. Exact circuits for $L\restrict{1},\ldots,L\restrict{r}$ of size at most $\tilde s(r)\leq m^{2k}$ exist, and together with any table of complexity at least $H$ they satisfy condition~\ref{cond:last}, by Lemma~\ref{lem:properties of Q,R}. Hence $1^mx\in L^{(k)}$ if and only if $x\in L$, for every $x\in\bools{r}$, and hardwiring the first $m$ inputs of $C'_n$ to $1$ gives a circuit for $L\restrict{r}$ of size at most $\beta n^k\leq\beta3^kA^k=\beta3^k\max\{r^k,\sqrt{\tilde s(r)}\}$. Since the right-hand side does not decrease with $r$, the same bound holds for $\tilde s(r)=\max_{i\leq r}s(i)$, so $\tilde s(r)\leq\max\{\beta3^kr^k,(\beta3^k)^2\}=\BigO(r^k)$.
\end{proof}

\begin{lemma}
\label{lem L_k in ONP^MCSP}
$L^{(k)} \in \ONP^{\MCSP[1]}.$
\end{lemma}

\begin{proof}
The verifier parses the input into $1^m$ and $x$ (and rejects if it does not parse so) and sets $r=|x|$. 
The verifier assumes that the 
witness consists of circuits $C_1,\ldots,C_r$ and a table $\mathit{tt}$
(so good circuits will work for every yes-instance of length $n$).
It makes the single query $(\mathit{tt},H-1)$ to $\MCSP$, and accepts if and only if the answer is negative (that is, $\CC(\mathit{tt})\geq H$), $Q_S(C_1,\ldots,C_r,\mathit{tt})=1$ and $R_S(C_r,x,\mathit{tt})=1$. This takes polynomial time for fixed $k$. If the verifier accepts, then $C_r$ is $r^{-c}$-close to $L\restrict{r}$ by Lemma~\ref{lem:properties of Q,R}, so $R_S(C_r,x,\mathit{tt})=L(x)=1$, and the witness guarantees condition~\ref{cond:last}; hence $1^mx\in L^{(k)}$. Conversely, if $L^{(k)}$ contains some string of length $n$, fix circuits and a table satisfying condition~\ref{cond:last}; for every input $1^mx\in L^{(k)}$ of length $n$ they make the verifier accept (by Lemma~\ref{lem:properties of Q,R}). 
\end{proof}

\begin{corollary}
\label{cor:pspace collapse}
If $\PSPACE \subseteq \ppoly$ (or equivalently $L \in \ppoly$) then $\PSPACE =  \ONP^{\MCSP[1]}$.
\end{corollary}

\begin{proof}
Let $A\in\PSPACE$, and fix a polynomial-time oracle machine $M^\bullet$ with $M^L=A$ whose queries on inputs of length $n$ have length at most $d(n)$; the answer to the empty query is hardwired. By the hypothesis, there is a polynomial $S=S(n)\geq d(n)$ such that every slice $L\restrict{i}$ with $i\leq d(n)$ has a circuit of size at most $S$. The witness for inputs of length $n$ consists of circuits $C_1,\ldots,C_{d(n)}$ of size at most $S$ and a table $\mathit{tt}$ with $\CC(\mathit{tt})\geq H(S)$, which is certified by one query to $\MCSP$. The verifier checks $Q_S(C_1,\ldots,C_{d(n)},\mathit{tt})=1$, then simulates $M$ on $x$, answering every query $z$ by $R_S(C_{\size{z}},z,\mathit{tt})$. Exact circuits pass for every table, and for every passing witness all answers are correct by Lemma~\ref{lem:properties of Q,R}. Hence the verifier accepts $x$ with some witness if and only if $x\in A$, and the same witness serves all inputs of length $n$. 
\end{proof}

\begin{remark}
One can also infer Corollary~\ref{cor:pspace collapse} from known results: under its hypothesis, $\PSPACE=\OMA$ \cite{LFKN90,Shamir92}
 and $\OMA\subseteq\ONP^{\MCSP[1]}$, since the verifier can guess a truth table that fools Arthur's computation, certify its hardness by one query and take the majority over all seeds. We include the direct proof because it gives more (see Section~\ref{sec:extension} below). Under the same hypothesis, Impagliazzo, Kabanets, and Volkovich proved $\PSPACE=\ZPP^{\MCSP}$ \cite[Theorem~1]{IKV18}; their algorithm uses multiple queries to $\MCSP$.
    \end{remark}

\begin{restated}{Theorem~\ref{THM:main2}}
For any $k \geq 1$: $\ONP^{\MCSP[1]} \not \subseteq \bsize[n^k]$.
\end{restated}

\begin{proof}
The proof is by a win-win argument:
\begin{itemize}
    \item Case 1: $L \in \ppoly$. By Corollary~\ref{cor:pspace collapse}, $\PSPACE = \ONP^{\MCSP[1]}$, and $\PSPACE\not\subseteq\bsize[n^k]$ by Kannan's theorem \cite{Kannan82}.
    \item Case 2: $L \not \in \ppoly$. Assume for a contradiction that  $\ONP^{\MCSP[1]} \subseteq \bsize[n^k]$ for some $k \geq 1$. Then by Lemma~\ref{lem L_k in ONP^MCSP} also $L^{(k)} \in  \bsize[n^k]$. Subsequently, by Lemma~\ref{lem:size}, $L \in \ppoly$, a contradiction.\qedhere
\end{itemize}
\end{proof}

\subsection{Extension and discussion}\label{sec:extension}
One can observe that in the verifiers of Lemma~\ref{lem L_k in ONP^MCSP} and Corollary~\ref{cor:pspace collapse}, the test examines the witness using only the input length $n$, and once the test passes, the decoder computes the answer for \emph{every} input of length $n$ deterministically. Such computations are captured by the following class, a special case of the oblivious generator--tester--decoder classes of Hirsch and Volkovich (we give a definition for this specific case below;
for the general case, see \cite[Definition~2.10]{HV26a})
as well as a certain relativized version of the $\YP^*$ class
of Aaronson and Drucker \cite{AD14}. 

\begin{definition}
A language $K$ belongs to $\OGTD[\poly,\P^{\MCSP[1]},\P]$ if there are a polynomial $p$, a deterministic polynomial-time oracle machine $T^\bullet$ (the tester) that makes at most one query (to $\MCSP$), and a deterministic polynomial-time machine $D$ (the decoder) such that for every $n$: (i) some $w_n\in\bools{p(n)}$ satisfies $T^{\MCSP}(1^n,w_n)=1$; and (ii) every $w\in\bools{p(n)}$ with $T^{\MCSP}(1^n,w)=1$ satisfies $D(x,w)=K(x)$ for every $x\in\bools{n}$.
\end{definition}

Clearly, $\OGTD[\poly,\P^{\MCSP[1]},\P]\subseteq\ONP^{\MCSP[1]}\cap\co\ONP^{\MCSP[1]}$.
One can observe that in the proof of Corollary~\ref{cor:pspace collapse} the witness
is ``certified'' by the tester that does not use the input (but uses a single query to $\MCSP$).
Then the ``certified'' witness will work for any input of that size,
and the decoder answers in polynomial time without the use of any oracle. Therefore: 

\begin{corollary}
\label{cor:pspace collapse-new}
If $\PSPACE \subseteq \ppoly$ then $\PSPACE = \OGTD[\poly,\P^{\MCSP[1]},\P]$.
\end{corollary}


For the padded language itself, the tester and decoder of Lemma~\ref{lem L_k in ONP^MCSP} satisfy both conditions at every length $n$ at which $L^{(k)}$ is nonempty, but at the other lengths no witness may pass. With one bit of advice indicating these lengths (when the bit is $0$, a fixed dummy witness is accepted and the decoder outputs $0$), we obtain $L^{(k)}\in\OGTD[\poly,\P^{\MCSP[1]},\P]/1$; together with Corollary~\ref{cor:pspace collapse-new}, the proof of Theorem~\ref{THM:main2} then gives fixed-polynomial lower bounds for this advised class. Whether this can be done without advice remains open.

\begin{remark}\label{rem:OL2P}
In fact, $L^{(k)}$ agrees with a language in $\OLtP$ at every length at which it is nonempty. 
Namely, \cite{HVW26} proves that 
$\OLtP$ has an equivalent more strict definition (called $\mathsf{OMIN}$, Definition~2.17 in that paper):
the polynomial-time computable linear order is oblivious of the input
(the comparator does not see the input at all),
then a polynomial-time deterministic decoder gives the answer.
Fix an input length $n$ at which $L^{(k)}$ is nonempty, with parameters $m$ and $r$. Hardwiring 
``good'' circuits and hard truth table into $R_S$ gives exact circuits for $L\restrict{1},\ldots,L\restrict{r}$ of size at most $S'=s'(n)$, for a fixed polynomial $s'$. Let $E$ be the circuit that maps padded descriptions of circuits of size less than $H(S')$, of length $2^{\ell(S')-1}$, to their truth tables of length $2^{\ell(S')}$, and let $<_E$ be the linear order of Korten and Pitassi \cite[Theorem~1]{KP24} (cf. \cite[Lemma~3.1]{HVW26}), whose minimum $u^*$ yields a string $T(u^*)$ outside the image of $E$, that is, a truth table with $\CC(T(u^*))\geq H(S')$. Order the pairs $(u,(D_1,\ldots,D_r))$ of strings and tuples of circuits of size at most $S'$ first by $u$ according to $<_E$; for equal $u$, put the tuples with $Q_{S'}(D_1,\ldots,D_r,T(u))=1$ first, and break the remaining ties lexicographically. Since exact circuits pass with every sufficiently hard table, the minimum pair consists of $u^*$ and a tuple that passes with $T(u^*)$. The decoder checks the prefix of its input $1^mx$ and outputs $R_{S'}(D_r,x,T(u^*))$, which equals $L(x)$ by Lemma~\ref{lem:properties of Q,R}. The order and the decoder depend only on $n$. Since $L^{(k)}$ is empty at the other lengths, a circuit lower bound for $L^{(k)}$ carries over to the resulting language (which does not give a new lower bound since fixed-polynomial lower bounds for $\OLtP$ are known \cite{HVW26}; however, it locates our hard language).
\end{remark}

\section[Open questions]{Open questions}\label{sec:questions}

\begin{enumerate}
\item Is $\bigcap_B \BPP^{\MCSP^B} \subseteq \AM \mathrel{\cap} \coAM$
true? (Conjecture~\ref{conj:many}) 
Can the techniques of \cite{GLSD26} be extended to prove it, at least for reductions that use the same machine for all oracles $B$, as ours does? As explained after the conjecture, it would imply that adaptive black-box reductions from $\NP$ to inverting a polynomial-time computable function on average exist only if $\NP\subseteq\coAM$.
\item Is $\bigcap_B\ONP^{\MCSP^B[1]}\not\subseteq\bsize[n^k]$, that is, does Theorem~\ref{THM:main2} hold for this oracle-independent class? Our proof gives $\ONP^{\MCSP^B[1]}\not\subseteq\bsize[n^k]$ for every $B$, but the hard language depends on $B$. Since $\bigcap_B\P^{\MCSP^B}=\P$ \cite[Theorem~1.1]{HW16}, it is natural to ask whether $\bigcap_B\NP^{\MCSP^B}=\NP$; if both held, then $\NP\not\subseteq\bsize[n^k]$ for every $k$.
\item Is there a single-valued randomized polynomial-time algorithm for $\Avoid$ with an $\MCSP$ oracle? By Remark~\ref{rem:single-valued}, it would give fixed-polynomial lower bounds for $\BPP^{\MCSP}$ without advice.
\item Can one prove fixed-polynomial lower bounds without advice for $\ZPP^{\MCSP}$ (cf.~\cite{IKV23b}), or for $\OGTD[\poly,\P^{\MCSP[1]},\P]$ (Section~\ref{sec:extension})?
\end{enumerate}

\section*{Declaration of generative AI and AI-assisted technologies in the manuscript preparation process}
This paper has started as an update to \cite{HV25}.
During the preparation of its text the authors used various versions of ChatGPT and Claude,
discussed with them recently published results and our updates regarding lower bounds,
in particular ChatGPT verified our arguments and suggested fixes and extensions and Claude assisted in
reworking the text composition.
After using these tools, the authors reviewed and edited the content as needed and take full responsibility for the content of the published article.

\bibliographystyle{alpha}
\bibliography{bibliography}

@inproceedings{Aaronson06,
 author               = {S. Aaronson},
 booktitle            = {21st Annual {IEEE} Conference on Computational Complexity {(CCC} 2006), 16-20 July 2006, Prague, Czech Republic},
 pages                = {340--354},
 publisher            = {{IEEE} Computer Society},
 title                = {Oracles Are Subtle But Not Malicious},
 url                  = {https://doi.org/10.1109/CCC.2006.32},
 year                 = {2006},
 }

@article{ABKMR06,
 author               = {E. Allender and H. Buhrman and M. Kouck{\'{y}} and D. van Melkebeek and D. Ronneburger},
 journal              = {{SIAM} J. Comput.},
 number               = {6},
 pages                = {1467--1493},
 title                = {Power from Random Strings},
 url                  = {http://dx.doi.org/10.1137/050628994},
 volume               = {35},
 year                 = {2006},
 }

@article{AD14,
 author               = {S. Aaronson and A. Drucker},
 doi                  = {10.1137/110856939},
 journal              = {{SIAM} J. Comput.},
 number               = {3},
 pages                = {1131--1183},
 title                = {A Full Characterization of Quantum Advice},
 url                  = {https://doi.org/10.1137/110856939},
 volume               = {43},
 year                 = {2014},
 }

@inproceedings{AGGM06,
 author               = {A. Akavia and O. Goldreich and S. Goldwasser and D. Moshkovitz},
 booktitle            = {Proceedings of the 38th Annual {ACM} Symposium on Theory of Computing ({STOC})},
 doi                  = {10.1145/1132516.1132614},
 note                 = {Erratum in STOC 2010, pages 795--796, doi:10.1145/1806689.1806798},
 pages                = {701--710},
 title                = {On Basing One-Way Functions on {NP}-Hardness},
 year                 = {2006},
 }

@article{AielloHastad91,
 author               = {W. Aiello and J. H{\aa}stad},
 doi                  = {10.1016/0022-0000(91)90006-Q},
 journal              = {Journal of Computer and System Sciences},
 number               = {3},
 pages                = {327--345},
 title                = {Statistical Zero-Knowledge Languages Can Be Recognized in Two Rounds},
 volume               = {42},
 year                 = {1991},
 }

@inproceedings{AllenderDas14,
 author               = {E. Allender and B. Das},
 booktitle            = {Mathematical Foundations of Computer Scienc {MFCS}},
 pages                = {25--32},
 title                = {Zero Knowledge and Circuit Minimization},
 year                 = {2014},
 }

@article{BCGKT96,
 author               = {N. H. Bshouty and R. Cleve and R. Gavald{\`{a}} and S. Kannan and C. Tamon},
 journal              = {J. Comput. Syst. Sci.},
 number               = {3},
 pages                = {421--433},
 title                = {Oracles and Queries That Are Sufficient for Exact Learning},
 volume               = {52},
 year                 = {1996},
 }

@inproceedings{BogdanovBrzuska15,
 author               = {A. Bogdanov and C. Brzuska},
 booktitle            = {Theory of Cryptography ({TCC} 2015)},
 doi                  = {10.1007/978-3-662-46494-6_1},
 pages                = {1--6},
 publisher            = {Springer},
 series               = {Lecture Notes in Computer Science},
 title                = {On Basing Size-Verifiable One-Way Functions on {NP}-Hardness},
 year                 = {2015},
 }

@article{Cai2007,
 author               = {J.-Y. Cai},
 journal              = {Journal of Computer and System Sciences},
 number               = {1},
 pages                = {25--35},
 publisher            = {Elsevier},
 title                = {${S_2P} \subseteq {ZPP^{NP}}$},
 volume               = {73},
 year                 = {2007},
 }

@article{CGLOSSD24,
 author               = {E. Chung and A. Golovnev and Z. Li and M. Obremski and S. Saraogi and N. Stephens{-}Davidowitz},
 journal              = {Electronic Colloquium on Computational Complexity},
 note                 = {Revision 1, September 18, 2024},
 title                = {The Hardness of Range Avoidance for Randomized Algorithms Implies {Minicrypt}},
 url                  = {https://eccc.weizmann.ac.il/report/2023/193/revision/1/},
 volume               = {{TR23-193}},
 year                 = {2024},
 }

@inproceedings{CGLOSSD26,
 author               = {E. Chung and A. Golovnev and Z. Li and M. Obremski and S. Saraogi and N. Stephens{-}Davidowitz},
 booktitle            = {46th IARCS Annual Conference on Foundations of Software Technology and Theoretical Computer Science (FSTTCS 2026)},
 doi                  = {10.4230/LIPIcs.FSTTCS.2026.22},
 pages                = {22:1--22:22},
 publisher            = {Schloss Dagstuhl -- Leibniz-Zentrum f{\"u}r Informatik},
 series               = {LIPIcs},
 title                = {The Hardness of Range Avoidance for Randomized Algorithms Implies {Minicrypt}},
 url                  = {https://doi.org/10.4230/LIPIcs.FSTTCS.2026.22},
 volume               = {400},
 year                 = {2026},
 }

@inproceedings{CR06,
 author               = {V. T. Chakaravarthy and S. Roy},
 booktitle            = {STACS},
 pages                = {230-241},
 title                = {Oblivious Symmetric Alternation},
 year                 = {2006},
 }

@article{CR11,
 author               = {V. T. Chakaravarthy and S. Roy},
 journal              = {Comput. Complex.},
 number               = {3},
 pages                = {505--558},
 title                = {{A}rthur and {M}erlin as Oracles},
 url                  = {https://doi.org/10.1007/s00037-011-0015-3},
 volume               = {20},
 year                 = {2011},
 }

@article{Fortnow89,
 author               = {L. Fortnow},
 journal              = {Advances in Computing Research},
 pages                = {327--343},
 title                = {The Complexity of Perfect Zero-Knowledge},
 volume               = {5},
 year                 = {1989},
 }

@inproceedings{FSW09,
 author               = {L. Fortnow and R. Santhanam and R. Williams},
 booktitle            = {Proceedings of the 24th Annual {IEEE} Conference on Computational Complexity, {CCC} 2009, Paris, France, 15-18 July 2009},
 pages                = {19--26},
 publisher            = {{IEEE} Computer Society},
 title                = {Fixed-Polynomial Size Circuit Bounds},
 url                  = {https://doi.org/10.1109/CCC.2009.21},
 year                 = {2009},
 }

@inproceedings{GLSD26,
 author               = {S. Ghentiyala and Z. Li and N. Stephens{-}Davidowitz},
 booktitle            = {Proceedings of the 58th Annual {ACM} Symposium on Theory of Computing, {STOC} 2026, Salt Lake City, UT, USA, June 22-26, 2026},
 doi                  = {10.1145/3798129.3800898},
 pages                = {1925--1936},
 publisher            = {{ACM}},
 title                = {Range Avoidance, Arthur-Merlin, and {TFNP}},
 url                  = {https://doi.org/10.1145/3798129.3800898},
 year                 = {2026},
 }

@inproceedings{GLV24,
 author               = {K. Gajulapalli and Z. Li and I. Volkovich},
 booktitle            = {44th {IARCS} Annual Conference on Foundations of Software Technology and Theoretical Computer Science, {FSTTCS} 2024},
 doi                  = {10.4230/LIPICS.FSTTCS.2024.23},
 note                 = {Full version at https://eccc.weizmann.ac.il/report/2024/049},
 pages                = {23:1--23:19},
 publisher            = {Schloss Dagstuhl - Leibniz-Zentrum f{\"{u}}r Informatik},
 series               = {LIPIcs},
 title                = {Oblivious Complexity Classes Revisited: Lower Bounds and Hierarchies},
 url                  = {https://doi.org/10.4230/LIPIcs.FSTTCS.2024.23},
 volume               = {323},
 year                 = {2024},
 }

@article{GoldreichMeir2015,
 author               = {O. Goldreich and O. Meir},
 journal              = {ACM Transactions on Computation Theory (TOCT)},
 number               = {4},
 pages                = {1--13},
 publisher            = {ACM New York, NY, USA},
 title                = {Input-oblivious proof systems and a uniform complexity perspective on {P}/poly},
 volume               = {7},
 year                 = {2015},
 }

@inproceedings{Hirahara22,
 author               = {S. Hirahara},
 booktitle            = {63rd IEEE Annual Symposium on Foundations of Computer Science (FOCS)},
 doi                  = {10.1109/FOCS54457.2022.00095},
 pages                = {968--979},
 publisher            = {IEEE},
 title                = {{NP}-Hardness of Learning Programs and Partial {MCSP}},
 url                  = {https://doi.org/10.1109/FOCS54457.2022.00095},
 year                 = {2022},
 }

@inproceedings{HiraharaIlango25,
 author               = {S. Hirahara and R. Ilango},
 booktitle            = {66th IEEE Annual Symposium on Foundations of Computer Science ({FOCS})},
 doi                  = {10.1109/FOCS63196.2025.00087},
 pages                = {1648--1664},
 publisher            = {IEEE},
 title                = {{NP}-hardness of the Minimum Circuit Size Problem from Well-Studied Assumptions},
 year                 = {2025},
 }

@phdthesis{HiraharaThesis,
 author               = {S. Hirahara},
 doi                  = {10.15083/0002002634},
 school               = {The University of Tokyo},
 title                = {Worst-Case and Average-Case Complexity of Minimum Circuit Size Problem and Its Variants},
 url                  = {https://doi.org/10.15083/0002002634},
 year                 = {2019},
 }

@inproceedings{HP15,
 author               = {J. M. Hitchcock and A. Pavan},
 booktitle            = {35th {IARCS} Annual Conference on Foundation of Software Technology and Theoretical Computer Science, {FSTTCS}},
 pages                = {236--245},
 title                = {On the {NP}-Completeness of the Minimum Circuit Size Problem},
 url                  = {http://dx.doi.org/10.4230/LIPIcs.FSTTCS.2015.236},
 year                 = {2015},
 }

@article{HV25,
 author               = {E. A. Hirsch and I. Volkovich},
 doi                  = {10.48550/ARXIV.2512.21764},
 eprint               = {2512.21764},
 eprinttype           = {arXiv},
 journal              = {CoRR},
 title                = {A Note on Avoid vs {MCSP}},
 url                  = {https://doi.org/10.48550/arXiv.2512.21764},
 volume               = {abs/2512.21764},
 year                 = {2025},
 }

@article{HV26a,
 author               = {E. A. Hirsch and I. Volkovich},
 eprint               = {TR26-328},
 eprinttype           = {ECCC},
 journal              = {Electron. Colloquium Comput. Complex.},
 title                = {The Ultimate {K}arp-{L}ipton Collapse},
 url                  = {https://eccc.weizmann.ac.il/report/2026/328/},
 volume               = {{TR26-328}},
 year                 = {2026},
 }

@article{HVW26,
 author               = {E. A. Hirsch and I. Volkovich and R. R. Williams},
 eprint               = {TR26-250},
 eprinttype           = {ECCC},
 journal              = {Electron. Colloquium Comput. Complex.},
 title                = {Input-oblivious complexity classes in the second level of the Polynomial Hierarchy},
 url                  = {https://eccc.weizmann.ac.il/report/2026/250/},
 volume               = {{TR26-250}},
 year                 = {2026},
 }

@inproceedings{HW16,
 author               = {S. Hirahara and O. Watanabe},
 booktitle            = {31st Conference on Computational Complexity, {CCC}},
 pages                = {18:1--18:20},
 title                = {Limits of Minimum Circuit Size Problem as Oracle},
 url                  = {http://dx.doi.org/10.4230/LIPIcs.CCC.2016.18},
 year                 = {2016},
 }

@inproceedings{IKV18,
 author               = {R. Impagliazzo and V. Kabanets and I. Volkovich},
 booktitle            = {33rd Computational Complexity Conference {CCC}},
 pages                = {7:1--7:20},
 title                = {The Power of Natural Properties as Oracles},
 url                  = {https://doi.org/10.4230/LIPIcs.CCC.2018.7},
 year                 = {2018},
 }

@article{IKV23b,
 author               = {R. Impagliazzo and V. Kabanets and I. Volkovich},
 journal              = {Comput. Complex.},
 number               = {2},
 pages                = {6},
 title                = {The Power of Natural Properties as Oracles},
 url                  = {https://doi.org/10.1007/s00037-023-00241-0},
 volume               = {32},
 year                 = {2023},
 }

@inproceedings{Ilango20b,
 author               = {R. Ilango},
 booktitle            = {11th Innovations in Theoretical Computer Science Conference, {ITCS}},
 pages                = {34:1--34:26},
 publisher            = {Schloss Dagstuhl - Leibniz-Zentrum f{\"{u}}r Informatik},
 series               = {LIPIcs},
 title                = {Approaching {MCSP} from Above and Below: Hardness for a Conditional Variant and {AC}{0}[p]},
 url                  = {https://doi.org/10.4230/LIPIcs.ITCS.2020.34},
 volume               = {151},
 year                 = {2020},
 }

@inproceedings{Ilango23,
 author               = {R. Ilango},
 booktitle            = {64th {IEEE} Annual Symposium on Foundations of Computer Science, {FOCS} 2023, Santa Cruz, CA, USA, November 6-9, 2023},
 doi                  = {10.1109/FOCS57990.2023.00048},
 pages                = {733--742},
 publisher            = {{IEEE}},
 title                = {{SAT} Reduces to the Minimum Circuit Size Problem with a Random Oracle},
 url                  = {https://doi.org/10.1109/FOCS57990.2023.00048},
 year                 = {2023},
 }

@inproceedings{ILO20,
 author               = {R. Ilango and B. Loff and I. Carboni Oliveira},
 booktitle            = {35th Conference on Computational Complexity, {CCC}},
 pages                = {22:1--22:36},
 publisher            = {Schloss Dagstuhl - Leibniz-Zentrum f{\"{u}}r Informatik},
 series               = {LIPIcs},
 title                = {{NP}-Hardness of Circuit Minimization for Multi-Output Functions},
 volume               = {169},
 year                 = {2020},
 }

@inproceedings{ILW23,
 address              = {New York, NY, USA},
 author               = {R. Ilango and J. Li and R. R. Williams},
 booktitle            = {Proceedings of the 55th Annual ACM Symposium on Theory of Computing},
 isbn                 = {9781450399135},
 pages                = {1076 1089},
 publisher            = {Association for Computing Machinery},
 series               = {STOC 2023},
 title                = {Indistinguishability Obfuscation, Range Avoidance, and Bounded Arithmetic},
 url                  = {https://doi.org/10.1145/3564246.3585187},
 year                 = {2023},
 }

@article{JerdWPHP,
 author               = {E. Je{\v{r}}{\'{a}}bek},
 journal              = {Annals of Pure and Applied Logic},
 pages                = {1--37},
 title                = {Dual weak pigeonhole principle, boolean complexity, and derandomization},
 volume               = {129},
 year                 = {2004},
 }

@inproceedings{KabanetsCai00,
 author               = {V. Kabanets and J. Cai},
 booktitle            = {Proceedings of the 32nd Annual ACM Symposium on Theory of Computing (STOC)},
 pages                = {73-79},
 title                = {Circuit minimization problem},
 year                 = {2000},
 }

@article{Kannan82,
 author               = {R. Kannan},
 journal              = {Information and Control},
 number               = {1-3},
 pages                = {40--56},
 title                = {Circuit-Size Lower Bounds and Non-Reducibility to Sparse Sets},
 volume               = {55},
 year                 = {1982},
 }

@inproceedings{KKMP21,
 address              = {Dagstuhl, Germany},
 author               = {R. Kleinberg and O. Korten and D. Mitropolsky and C. Papadimitriou},
 booktitle            = {12th Innovations in Theoretical Computer Science Conference (ITCS 2021)},
 editor               = {James R. Lee},
 isbn                 = {978-3-95977-177-1},
 issn                 = {1868-8969},
 pages                = {44:1--44:18},
 publisher            = {Schloss Dagstuhl--Leibniz-Zentrum f{\"u}r Informatik},
 series               = {Leibniz International Proceedings in Informatics (LIPIcs)},
 title                = {{Total Functions in the Polynomial Hierarchy}},
 url                  = {https://drops.dagstuhl.de/opus/volltexte/2021/13583},
 volume               = {185},
 year                 = {2021},
 }

@inproceedings{korten2022hardest,
 author               = {O. Korten},
 booktitle            = {2021 IEEE 62nd Annual Symposium on Foundations of Computer Science (FOCS)},
 organization         = {IEEE},
 pages                = {433--444},
 title                = {The hardest explicit construction},
 year                 = {2022},
 }

@article{Korten25survey,
 author               = {O. Korten},
 journal              = {Bulletin of the EATCS},
 note                 = {The Computational Complexity Column},
 title                = {Range Avoidance and the Complexity of Explicit Constructions},
 volume               = {145},
 year                 = {2025},
 }

@article{KP24,
 author               = {O. Korten and T. Pitassi},
 journal              = {Electron. Colloquium Comput. Complex.},
 title                = {{S}trong vs. {W}eak {R}ange {A}voidance and the {L}inear {O}rdering {P}rinciple},
 url                  = {https://eccc.weizmann.ac.il/report/2024/076},
 volume               = {{TR24-076}},
 year                 = {2024},
 }

@book{KraGen25,
 author               = {J. Kraj\'{\i}\v{c}ek},
 isbn                 = {9781009611701},
 publisher            = {Cambridge University Press},
 series               = {London Mathematical Society Lecture Note Series},
 title                = {Proof Complexity Generators},
 year                 = {2025},
 }

@article{Krajicek01,
 author               = {Jan Kraj{\'\i}{\v{c}}ek},
 journal              = {Fundamenta Mathematicae},
 pages                = {123--140},
 title                = {On the Weak Pigeonhole Principle},
 volume               = {170},
 year                 = {2001},
 }

@article{KW98,
 author               = {J. K{\"{o}}bler and O. Watanabe},
 journal              = {{SIAM} J. Comput.},
 number               = {1},
 pages                = {311--324},
 title                = {New Collapse Consequences of {NP} Having Small Circuits},
 volume               = {28},
 year                 = {1998},
 }

@inproceedings{LFKN90,
 author               = {C. Lund and L. Fortnow and H. Karloff and N. Nisan.},
 booktitle            = {Proceedings of the Thirty First Annual Symposium on Foundations of Computer Science},
 journal              = {Thirty First Annual Symposium on Foundations of Computer Science},
 pages                = {1-10},
 title                = {Algebraic Methods for Interactive Proofs.},
 year                 = {1990},
 }

@misc{LiYang26,
 author               = {J. Li and T. Yang},
 eprint               = {2612.15900},
 note                 = {arXiv:2612.15900. To appear in ITCS 2027},
 title                = {Generalized Range Avoidance, Collision Avoidance, and Reductions},
 url                  = {https://arxiv.org/abs/2612.15900},
 year                 = {2026},
 }

@article{MW17,
 author               = {C. D. Murray and R. R. Williams},
 doi                  = {10.4086/toc.2017.v013a004},
 journal              = {Theory of Computing},
 number               = {4},
 pages                = {1--22},
 title                = {On the (Non) {NP}-Hardness of Computing Circuit Complexity},
 volume               = {13},
 year                 = {2017},
 }

@article{NisanWigderson94,
 address              = {Orlando, FL, USA},
 author               = {N. Nisan and A. Wigderson},
 issn                 = {0022-0000},
 journal              = {J. Comput. Syst. Sci.},
 number               = {2},
 pages                = {149--167},
 publisher            = {Academic Press, Inc.},
 title                = {Hardness vs. randomness},
 volume               = {49},
 year                 = {1994},
 }

@article{Okamoto00,
 author               = {T. Okamoto},
 journal              = {J. Comput. Syst. Sci.},
 number               = {1},
 pages                = {47--108},
 title                = {On Relationships between Statistical Zero-Knowledge Proofs},
 volume               = {60},
 year                 = {2000},
 }

@article{PWW88,
 author               = {J. Paris and A. Wilkie and A. R. Woods},
 doi                  = {10.1017/S0022481200028061},
 journal              = {J. Symb. Log.},
 number               = {4},
 pages                = {1235--1244},
 title                = {Provability of the Pigeonhole Principle and the Existence of Infinitely Many Primes},
 url                  = {https://doi.org/10.1017/S0022481200028061},
 volume               = {53},
 year                 = {1988},
 }

@article{RazborovRudich97,
 author               = {A. A. Razborov and S. Rudich},
 journal              = {J. of Computer and System Sciences},
 number               = {1},
 pages                = {24-35},
 title                = {Natural Proofs},
 volume               = {55},
 year                 = {1997},
 }

@article{Santhanam09,
 author               = {R. Santhanam},
 journal              = {SIAM J. Comput.},
 number               = {3},
 pages                = {1038-1061},
 title                = {Circuit Lower Bounds for {M}erlin--{A}rthur Classes},
 volume               = {39},
 year                 = {2009},
 }

@article{Shamir92,
 author               = {A. Shamir},
 journal              = {J. ACM},
 number               = {4},
 pages                = {869-877},
 title                = {{IP = PSPACE}},
 volume               = {39},
 year                 = {1992},
 }

@article{Shen92,
 author               = {A. Shen},
 doi                  = {10.1145/146585.146613},
 journal              = {Journal of the ACM},
 number               = {4},
 pages                = {878--880},
 title                = {{IP} = {PSPACE}: Simplified Proof},
 volume               = {39},
 year                 = {1992},
 }

@article{SSV19,
 author               = {N. M. Sdroievski and M. V. G. da Silva and A. L. Vignatti},
 doi                  = {10.1016/J.TCS.2019.06.012},
 journal              = {Theor. Comput. Sci.},
 pages                = {204--212},
 title                = {The Hidden Subgroup Problem and {MKTP}},
 url                  = {https://doi.org/10.1016/j.tcs.2019.06.012},
 volume               = {795},
 year                 = {2019},
 }

@article{SV03,
 author               = {A. Sahai and S. P. Vadhan},
 journal              = {J. {ACM}},
 number               = {2},
 pages                = {196-249},
 title                = {A complete problem for statistical zero knowledge},
 volume               = {50},
 year                 = {2003},
 }

@article{Trakhtenbrot84,
 author               = {B. A. Trakhtenbrot},
 journal              = {{IEEE} Annals of the History of Computing},
 number               = {4},
 pages                = {384--400},
 title                = {A Survey of {R}ussian Approaches to Perebor (Brute-Force Searches) Algorithms},
 volume               = {6},
 year                 = {1984},
 }

@article{TV07,
 author               = {L. Trevisan and S. P. Vadhan},
 journal              = {Computational Complexity},
 number               = {4},
 pages                = {331-364},
 title                = {Pseudorandomness and Average-Case Complexity Via Uniform Reductions},
 volume               = {16},
 year                 = {2007},
 }

@article{Umans03,
 author               = {C. Umans},
 journal              = {J. of Computer and System Sciences},
 number               = {2},
 pages                = {419-440},
 title                = {Pseudo-random generators for all hardnesses.},
 volume               = {67},
 year                 = {2003},
 }

@inproceedings{Vereshchagin92,
 author               = {N. K. Vereshchagin},
 booktitle            = {Proceedings of the Seventh Annual Structure in Complexity Theory Conference},
 pages                = {138--143},
 title                = {On The Power of {PP}},
 year                 = {1992},
 }

@article{Vinodchandran05,
 author               = {N. V. Vinodchandran},
 journal              = {Theor. Comput. Sci.},
 number               = {1-2},
 pages                = {415--418},
 title                = {A note on the circuit complexity of {PP}},
 url                  = {https://doi.org/10.1016/j.tcs.2005.07.032},
 volume               = {347},
 year                 = {2005},
 }

@inproceedings{Volkovich14c,
 author               = {I. Volkovich},
 booktitle            = {Proceedings of the 41st ICALP},
 pages                = {1027-1038},
 title                = {On Learning, Lower Bounds and (un)Keeping Promises},
 year                 = {2014},
 }
\end{document}